\documentclass[trackchanges,twocolumn,amsmath]{aastex701}

\usepackage[T1]{fontenc}
\usepackage{ae,aecompl}
\usepackage{graphicx}	
\usepackage{amsmath}
\usepackage{amssymb}

\newcommand{\ssymbol}[1]{^{\@fnsymbol{#1}}}

\defcitealias{IPTA}{IPTA DR2}
\defcitealias{NE2001}{NE2001}
\defcitealias{YMW16}{YMW16}
\defcitealias{Dller08}{D08}
\defcitealias{Desvignes}{D16}
\defcitealias{Nano}{A18}
\defcitealias{Ding}{D20}
\defcitealias{Verbiest}{V08}
\defcitealias{Nicastro}{N95}
\defcitealias{Bassa}{B16}
\defcitealias{Kaplan}{K16}
\defcitealias{Rear16}{R16}
\defcitealias{Durant}{D12}
\defcitealias{Sanchez}{S20}
\defcitealias{Gonzalez11}{G11}
\defcitealias{Ding23}{D23}
\defcitealias{Deneva}{De12}
\defcitealias{Moran2023}{M23}
\defcitealias{Jennings}{J18}
\defcitealias{B1259_discovery}{J94}
\defcitealias{B1259_timing}{S14}
\defcitealias{Kaplan_0337}{K14}
\defcitealias{J1723}{C13}
\defcitealias{J1417}{S15}
\defcitealias{Johnston}{J93}
\defcitealias{J1036}{V25}
\defcitealias{B1259_dist}{MJ18}

\begin{document}{}

\title{Improving Distances to Binary Millisecond Pulsars with \emph{Gaia} Data Release 4}

\author[0000-0002-6437-5229]{Abigail Moran}
\email{abigail.moran@columbia.edu}
\affiliation{Department of Astronomy, Columbia University, New York, NY 10027, USA}

\author[0009-0000-5307-8897]{Annika Deutsch}
\email{adeutsch@email.virginia.edu }
\affiliation{National Radio Astronomy Observatory, 520 Edgemont Rd, Charlottesville, VA 22903, USA}
\affiliation{Department of Astronomy, University of Virginia, Charlottesville, VA 22904-4325, USA}

\author[0000-0001-6436-8216]{Bjorn Larsen}
\email{bjorn.larsen@yale.edu}
\affiliation{Department of Physics, Yale University, New Haven, CT 06511, USA}

\author[0000-0002-4307-1322]{Chiara M. F. Mingarelli}
\email{chiara.mingarelli@yale.edu}
\affiliation{Department of Physics, Yale University, New Haven, CT 06511, USA}
\affiliation{Center for Computational Astrophysics, Flatiron Institute, 162 5th Avenue, New York, NY 10010, USA}

\correspondingauthor{Abigail Moran {abigail.moran@columbia.edu}}

\begin{abstract}
\noindent We use \emph{Gaia} Data Release 4 (DR4) astrometry of binary companions to measure distances to 17 pulsars, 11 of which rely on \emph{Gaia} parallaxes alone. Expanding our previous search from 65 to 1006 pulsars, we identify 33 candidate optical counterparts. We recover all three confident associations from our DR3 search and rule out all four tentative associations. For the three recovered systems, \emph{Gaia} parallax uncertainties decrease by an average of $20\%$. We combine DR4 parallaxes with existing pulsar timing, very long baseline interferometry, and photometric measurements where available. While radio parallaxes dominate the distance constraints for the best timed pulsars, \emph{Gaia} provides increasingly precise distances to systems that are currently beyond the reach of radio astrometry. For PSR J1036$-$8317, we measure a distance of $2.44^{+0.70}_{-0.45}$ kpc, more than twice the distance predicted by either the NE2001 or YMW16 Galactic free-electron density model. These results demonstrate the growing utility of optical astrometry for mapping the Galactic millisecond pulsar population.
\end{abstract}


\section{Introduction} \label{sec:intro}
Millisecond pulsars (MSPs) are remarkable astrophysical objects which have been used to study a wide range of physical phenomena since their discovery \citep{backer}. Their ultra-stable rotational periods make them precise probes of their environments and of fundamental physics. MSPs have been used to measure the galactic potential of the Milky Way \citep{Philips, Chakrabarti, Moran24, Donlon24, Donlon25}, as well as to test general relativity in the strong-field regime \citep{Taylor_82, BackerHellings, Yunes13, Berti15}. 

The combined timing of an ensemble of MSPs can also be used as a detector for low-frequency gravitational-waves through pulsar timing arrays (PTAs). Recent observations by multiple PTA collaborations have revealed evidence for a stochastic gravitational-wave background, demonstrating the sensitivity of these arrays to gravitational waves at nanohertz frequencies \citep{HD83, NG_det, CPTA_det, PPTA_det, EPTA_det}.

Such applications in astrophysics rely on accurate MSP distance measurements. One commonly used approach is to infer distances from the pulsar's dispersion measure (DM), which quantifies the frequency-dependent delay of radio pulses caused by free electrons along the line of sight. Converting DM measurements into distances requires models of the Galactic free-electron distribution, such as those from \citet{NE2001} and \citet{YMW16}, hereafter \citetalias{NE2001} and \citetalias{YMW16}, respectively. However, uncertainties in these models typically translate into distance uncertainties of around $20\%$, limiting their usefulness for precision studies \citep{NE2001, YMW16}.

Parallax measurements provide a direct, geometric method for determining pulsar distances. In pulsar timing, parallax manifests as an annual variation in pulse arrival times \citep{BackerHellings}. However, the amplitude of this effect is very small for distant pulsars. Achieving a parallax measurement for a pulsar at a distance of $\sim 1$ kpc requires timing precision at the level of $1\mu$s \citep{Toscano}. Consequently, timing parallaxes are available for only a relatively small number of MSPs.

An alternative is to measure pulsar parallax using very long baseline interferometry (VLBI). By combining radio observations from widely separated telescopes, VLBI achieves high angular resolution (e.g. \citealt{Ding23}), allowing precise measurements of a pulsar's position across multiple observing epochs. The resulting annual positional displacement relative to distant reference sources provides a direct measurement of parallax \citep{Salter}.

For many MSPs however, VLBI and timing parallax measurements remain out of reach. To measure the distances to these pulsars, we turn to their binary companions. MSPs are recycled systems, having been spun up through accretion from a companion star earlier in their formation history, and therefore typically are in binary systems \citep{Lorimer}. Optical astrometry of the companions, available in catalogues such as \emph{Gaia} \citep{Jennings, Ant}, provides an independent means of measuring parallax and therefore distance. We previously applied this approach to \emph{Gaia} Data Releases 2 and 3, identifying optical companions to MSPs and using their astrometry to derive updated distance estimates \citep{Ming18, Moran2023} (hereafter \citetalias{Moran2023}).

The recent release of \emph{Gaia} Data Release 4 (DR4) offers improved astrometric measurements relative to previous data releases. The observing baseline has doubled relative to DR3, reducing the uncertainties in parallax and proper motion by factors of $2$ and $2\sqrt{2}$, respectively. DR4 also includes approximately $1$ billion additional sources with full astrometric, photometric, and spectroscopic information \citep{gaiaDR3, GaiaDR4}.

In this work, we search for optical counterparts to 1006 recycled pulsars using \emph{Gaia} DR4 \citep{GaiaDR4}. We describe our cross-matching procedure for this expanded sample in \autoref{subsec:cross_match}, along with a new method for calculating false alarm probabilities in \autoref{subsec:FAP}. We also describe our approach for incorporating existing distance measurements, where available, into combined distance estimates using Gaia parallaxes in \autoref{subsec:distance}. We present our results in \autoref{sec:results}, \autoref{app:known} and \autoref{app:masses}. We find that all three confident matches from our previous \emph{Gaia} DR3 study, \citetalias{Moran2023}, are again identified, and the four tentative associations are no longer detected. The expanded search also identifies 18 additional confident detections and two further tentative matches, and recovers ten more known companions that fail one of our tests. We discuss these results in \autoref{sec:discussion}. Our analysis code is publicly available at \texttt{\url{https://github.com/abby-moran/gaia_dr4_pulsars}}.

\section{Methods} \label{sec:methods}

Our sample comprises 1004 recycled pulsars, which we define as pulsars with surface magnetic fields below $10^{11} \ \mathrm{G}$ \citep{low_mag}. We also include PSR B1259$-$63 (hereafter B1259$-$63) and PSR J1141$-$6545, two exceptionally well timed non-recycled pulsars which may be useful for e.g. galactic potential measurements. This creates a catalogue of 1006 pulsars. Of these, 999 are drawn from the ATNF pulsar catalogue \citep{ATNF}\footnote{\url{https://www.atnf.csiro.au/research/pulsar/psrcat}}, and 7 are from MeerKAT \citep{Meerkat} and FAST \citep{fast1, fast2}. We also search with the positions and proper motions from published MeerKAT and FAST timing for 58 pulsars already listed in ATNF. This represents a substantial expansion of our previous search, which included only the 65 pulsars in the IPTA DR2 sample.

Below, we describe our cross-matching and verification procedures, followed by our method for combining distance measurements.
    
\subsection{Cross-Matching Pulsars with \emph{Gaia} DR4}\label{subsec:cross_match}

For each pulsar in our sample, we search for potential optical counterparts within a $5$ arcsecond radius circle around its position, requiring that any potential matches have parallax measurements. Since the \emph{Gaia} astrometry and pulsar positions are generally reported at different reference epochs, we first propagate the positions of the \emph{Gaia} sources to the corresponding pulsar reference epoch using their measured proper motions.

We compare the propagated positions and proper motions of each candidate with the corresponding pulsar measurements, requiring agreement within $3\sigma$ in both. We assume that the companion shares the pulsar's proper motion, taking the orbital motion to be negligible in all but one case. For PSR J1024$-$0719 (J1024$-$0719 hereafter), which is in an ultra-wide binary, the wide orbit produces a significant positional offset and additional proper motion, which we account for using the expected orbital separation and motion (see \autoref{subsec: J1024}).

As a check on our cross-match, we carry out a second search with independently written code \citep{Deutsch2026_PSRmatch}. It takes binary pulsars from version 2.9.0 of the ATNF pulsar catalogue \citep{ATNF}, excludes those in globular clusters (as associations are too difficult in such crowded environments), and adds a short list of confidently identified existing optical companions. Unlike the main search, in this independent check each pulsar is propagated to the \emph{Gaia} DR4 epoch (J2017.5). This search also includes both the main DR4 source table and the larger table of all sources with astrometry, searches within $1$ arcsecond (rather than $5$), and does not require a \emph{Gaia} parallax. 
Proper motions are compared using the uncertainties of both the pulsar and the \emph{Gaia} source, with an allowance for the orbital motion of the companion. The search recovers the same \emph{Gaia} source for 32 of the 33 companions in \autoref{Tab:res} and \autoref{Tab:known}. The exception, PSR J1544-2555, was not searched because the ATNF catalogue does not list a binary model for it (which is not a requirement in the main search).
Both searches draw largely on the same pulsar catalogue and on the same \emph{Gaia} data, thus their agreement tests the matching procedure and not the input astrometry. The code for this alternate search is publicly available at \url{https://github.com/AnnikaDeutsch/Binary-Pulsar-Distances}.

\subsection{False Alarm Probabilities}
\label{subsec:FAP}

We quantify the significance of each association with a false-alarm probability (FAP), defined as the probability that a source satisfying our selection criteria lies within the positional acceptance region by chance. To estimate the FAP, we first select all \emph{Gaia} sources with measured parallax values in an annulus around the pulsar position, excluding the closest sources to avoid including the associated candidate in the background estimate. 

We then keep only annulus sources whose proper motions agree with the pulsar's within $3\sigma$, accounting for the uncertainties in both measurements. We define a positional acceptance region $A$ by the $3\sigma$ uncertainties in the pulsar position, propagated to the \emph{Gaia} reference epoch and combined with the \emph{Gaia} position uncertainties. For J1024$-$0719, we instead use the expected orbital separation to define the positional region and include the expected orbital motion in the proper-motion comparison. For all other pulsars, orbital motion is taken to be zero. Assuming a locally uniform source density, the FAP is
\begin{equation}
\mathrm{FAP} = 1 - \exp(-\rho A),
\end{equation}
where $\rho$ is the surface density of annulus sources passing these cuts and $A$ is the area of the positional acceptance region.

Several pulsars have proper motions derived from previous \emph{Gaia} associations, meaning that applying a proper-motion cut to the annulus sources would not provide an independent constraint. We therefore omit this cut for these systems and instead use the density of all sources with measured parallaxes to compute the FAP as above. Similar approaches to estimating chance-alignment probabilities have been used in previous studies \citep{Ant}.

\begin{figure*}[]
\centering
\includegraphics[width=0.75\linewidth]{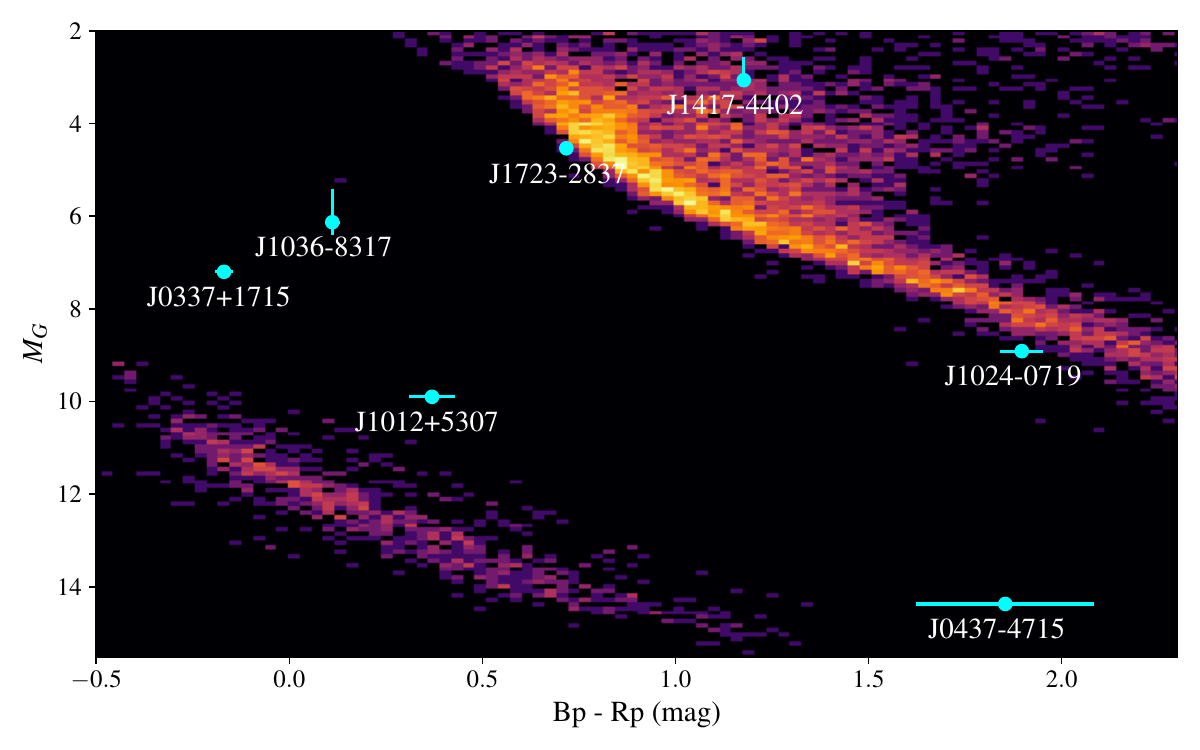}
	\caption {The color and magnitude of pulsar companions we have identified (teal) against a background of well-measured Gaia stars (purple and orange). The only companion not shown is that of B1259$-$63, which is missing some photometric data. }
    \label{fig:hrd}
\end{figure*}

We set detection thresholds (i.e., how small the FAP must be to classify a given match as a confident positive association) under multiple comparisons by controlling the false discovery rate (FDR; \citealt{BenjaminiHochberg1995}), using each individual FAP as a $p$-value. Here the FDR is the expected fraction of false positives among the total number of trials where a positive association is identified. We choose to control for FDR (as opposed to the more conservative family-wise error rate) since we want to increase the total number of true positive associations we can make using the \emph{Gaia} catalogue, while some small number of false positives can be tolerated as they may be ruled out in future studies. Following the procedure of \citet{BenjaminiHochberg1995}, we rank the $N=1006$ individual FAPs in ascending order (setting ${\rm FAP}=1$ for pulsars with no candidate match in \emph{Gaia}), and find the largest $k$ such that ${\rm FAP}_{(k)} \le \frac{k}{N}q$, ultimately claiming associations for all $k$ matches with the smallest FAP. This procedure caps the FDR to $q$, which we set to $q = 0.05$ (i.e., $5\%$ or less of the positive associations claimed within our sample are expected to be false positives), and the procedure is valid for independent or positively dependent trials \citep{BenjaminiYekutieli2001}, as we assume to be the case for classification of independent pulsar companions. After carrying out this procedure, we determine that the FAP must be at most $3 \times 10^{-4}$ (or $3.62\sigma$ significant) to be considered a positive association.

As a final check, we place the candidate companions on a color-magnitude diagram to assess their broad stellar types (e.g., white dwarfs or main-sequence stars). We correct the \emph{Gaia} photometry for interstellar extinction with \texttt{dustmaps} \citep{dustmaps_py}, adopting a three-dimensional dust map \citep{3D} where available and a two-dimensional map \citep{2D} elsewhere.  We compare these classifications with those reported in the literature, where available, to provide an additional check on the companion identifications. 

\subsection{Updating pulsar distances} \label{subsec:distance}
Following \citet{Lindegren2026}, once the companion candidates have been identified, we apply the \emph{Gaia} DR4 parallax correction to all sources and multiply the errors by an inflation factor of 1.07. In addition to distances, these corrections also affect pulsar mass measurements derived from astrometric observations of their binary companions, in some cases shifting the inferred masses significantly. We discuss this effect in \autoref{app:masses}.

We then combine the corrected \emph{Gaia} DR4 parallaxes with any available timing or VLBI parallax measurements. We obtain a joint parallax posterior from these independent measurements and apply the distance prior of \cite{bailer-jones2021} to derive the corresponding distance posterior. For pulsars with available photometric distance estimates, we further combine these with the distance posterior. We report the median of the resulting posterior as the distance measurement, with the 16th and 84th percentiles defining the lower and upper uncertainties.

\section{Results} \label{sec:results}

\begin{table*}
\centering
\begin{tabular}{|p{2.1cm}|p{1.9cm}|p{2.15cm}|p{1.6cm}|p{2.2cm}|p{1cm}|p{1cm}|p{1cm}|}
\hline
\hline
Pulsar & RA & DEC & Companion Type & Reference & DR2 & DR3 & DR4 \\
\hline
\hline
J0437$-$4715 & 04:37:15.91 & $-$47:15:09.21  & WD & \citetalias{Verbiest}, \citetalias{Johnston} & X & X & X \\
J1012$+$5307 & 10:12:33.44 & +53:07:02.30  & WD & \citetalias{Nicastro} & X & X  & X \\
J1024$-$0719 &  10:24:38.68 & $-$07:19:19.43  & MS & \citetalias{Kaplan}, \citetalias{Bassa} & X& X  & X \\
J1732$-$5049 & 17:32:47.77 & $-50$:$49$:$00.21$ & -- & \citetalias{Rear16} & * & * & -- \\
J1747$-$4036 & 17:47:48.72 & $-40$:$36$:$54.78$ & -- &-- & -- & * & -- \\
J1843$-$1113 & 18:43:41.26 & $-11$:$13$:$31.07$ & -- &-- & * & * & -- \\
B1259$-$63 & 13:02:47.64 & $-63$:50:08.63 & MS & \citetalias{B1259_discovery, B1259_timing}& \citetalias{Jennings} & -- & X \\
J1036$-$8317 & 10:36:40.59 & $-83$:17:56.14 & WD & \citetalias{J1036} & -- & -- & X \\
J0337$+$1715 & 03:37:43.83 & +17:15:14.83 & WD & \citetalias{Kaplan_0337} &\citetalias{Jennings}& -- & X \\
J1417$-$4402 & 14:17:30.60 & $-44$:02:57.40 & Giant & \citetalias{J1417} & \citetalias{Jennings} & -- & * \\
J1723$-$2837 &17:23:23.19 & $-28$:37:57.17 & MS & \citetalias{J1723} & \citetalias{Jennings}&  --& * \\

\hline
\hline
\end{tabular}
\caption{Summary of the pulsar systems discussed in this work, including sky positions, companions types (if known) and the references which identify these companions. White dwarf companions are abbreviated as WD and Main Sequence as MS. In the last three columns, an `X' indicates a positive cross-match was found above our detection thresholds of $3\sigma$ in \citetalias{Moran2023}, and $3.62 \sigma$ here. A `*' marker indicates a companion was found, but at a significance below our thresholds, and `--' indicates no companion was identified. The five bottom pulsars were not considered in our DR3 search, thus for these objects, the `--' should not be taken to indicate a negative cross-match. A reference in this column indicates a \emph{Gaia} match was identified in another work.}
\label{Tab:background}
\end{table*}

Our cross-match and verification procedure identifies 21 confident detections and two tentative matches. We discuss both tentative matches and six of the confident detections individually in this section. \autoref{Tab:known} lists the other 15 confident detections and ten more known companions that are in DR4 but fail one of our tests (\autoref{app:known}). These 25 comprise 23 redbacks and black widows from the catalogues of \citet{KoljonenLinares2023, KoljonenLinares2025}, as well as J0348$+$0432 and J0435$+$3233.
The properties of the eight systems discussed individually are summarized in \autoref{Tab:background}, with their main results presented in \autoref{Tab:res}.

We also show the companions discussed in this section in a color-magnitude diagram in \autoref{fig:hrd}, using \emph{Gaia} photometry and the distances inferred in this work. The companion to B1259$-$63 is omitted because some photometric data are unavailable. For comparison, we show a background sample of well-measured stars from the \emph{Gaia} catalogue, with their photometry corrected for extinction using the $E(B-V)$ estimates provided by \citet{Riello}. Several companions lie in the gap between the white-dwarf and main-sequence populations; we classify these objects as white dwarfs \citep{Nelson}.

Finally, we examine the effect of the \emph{Gaia} DR4 parallax correction on pulsar mass measurements for B1259$-$63 and two young pulsars outside our sample, PSRs J2032$+$4127 and J2108$+$4516, in \autoref{app:masses}.

We first discuss the tentative matches from \citetalias{Moran2023}, none of which are recovered in DR4 (\autoref{subsec:gaiaDR3}). We then examine the associations recovered in both \emph{Gaia} DR3 and DR4, followed by three new confident associations and two new tentative matches (\autoref{subsec:J0437}--\ref{J1417}).

\subsection{Previous Associations} \label{subsec:gaiaDR3}
In our previous analysis using \emph{Gaia} DR3, we identified tentative associations for PRSs J1732$-$5049, J1843$-$1113, and two candidate counterparts to J1747$-$4036 (J1732$-$5049, J1843$-$1113 and J1747$-$4036 hereafter ;\citetalias{Moran2023}). All four associations fell below our detection threshold of $3.0\sigma$, with significances of $2.9\sigma$, $2.3\sigma$, $2.3\sigma$, and $2.5\sigma$, respectively. None passes our updated selection criteria with DR4.

J1732$-$5049 has a previously reported companion \citep{IPTA}; however, the candidate lies 2270 mas from the pulsar in DR4, with offsets exceeding $100\sigma$ in both right ascension and declination. J1747$-$4036, which is classified as solitary in \citet{Kerr}, had two candidate counterparts in DR3. These sources have angular separations of 619 and 2500 mas in DR4, respectively. Finally, J1843$-$1113, for which no companion was previously known, was first identified as a candidate in DR2 \citep{Ming18} and again in DR3. In DR4, the candidate lies 1433 mas from the pulsar, with offsets exceeding $10\sigma$ in right ascension and approximately $4\sigma$ in declination. The DR4 astrometry therefore rules out all four previously proposed associations.

\subsection{J0437$-$4715: Confident Association} \label{subsec:J0437}

\begin{table*}
\centering
\renewcommand{\arraystretch}{1.2} 
\begin{tabular} 
{|p{1.8cm}|p{1.35cm}|p{1.35cm}|p{2.4cm}|p{1.8cm}|p{2.3cm}|p{2.35cm}|p{2.3cm}|}
 \hline
 \hline
 Pulsar & D\textsubscript{DM} (pc) \citetalias{NE2001} &D\textsubscript{DM} (pc) \citetalias{YMW16}& Previous Parallax (mas) & Detection Strength ($\sigma$) & Combined DR4 parallax (mas) & Combined DR4 Distance (pc) & Reference\\
 \hline
 \hline
J0437$-$4715 & 139 & 156 & $6.396 \pm 0.054$ & 7.76 & $6.385 \pm 0.046$ & 
$156.7_{-1.1}^{+1.1}$ & \citetalias{Dller08}, \citetalias{Rear16}\\
J1012+5307 & 411 & 805 & $1.17 \pm 0.04$ & 7.07 & $1.150 \pm 0.038$ & 
$871_{-28}^{+30}$ & \citetalias{Desvignes}, \citetalias{Ding23}\\
J1024$-$0719 & 383 & 376 & $0.93 \pm 0.05$ & 6.07 & $0.925 \pm 0.046$ & 
$1084^{+56}_{-51}$ & \citetalias{IPTA}, \citetalias{Ding23}\\
B1259$-$63 & 2788 & 2214 & $0.418 \pm 0.030^{\dagger}$ & 5.72 & $0.442 \pm 0.010$ & $2264_{-50}^{+52}$ & \citetalias{Jennings}, \citetalias{B1259_dist}\\
J1036$-$8317 & 1027 & 934 & --  & 6.56 & $0.426 \pm 0.096$ & $2441_{-454}^{+704}$ & -- \\
J0337+1715 & 764 & 816 & $0.73 \pm 0.24^{\dagger}$ & 5.22 & $0.910 \pm 0.125$ & $1264_{-75}^{+76}$ & \citetalias{Jennings}, \citetalias{Kaplan_0337}\\
J1417$-$4402 & 1597 & 2163 & $0.22 \pm 0.07^{\dagger}$ & 1.52 & $0.325 \pm 0.028$ & $3105_{-246}^{+292}$ & \citetalias{Jennings}\\
J1723$-$2837 & 740 & 720 & $1.08 \pm 0.05^{\dagger}$ & 3.09 & $1.149 \pm 0.031$ & $873_{-23}^{+24}$ & \citetalias{Jennings}, \citetalias{J1723}\\
 \hline
 \hline
\end{tabular}
 \caption{Summary of results for each pulsar with a companion in this work. The DM based distances are shown for reference, and have a standard error of $\pm 20\%$. When multiple previous parallax values exist, we show the most precise measurement. A $\dagger$ indicates that the previous parallax value is also from \emph{Gaia}, and therefore cannot be combined with the \emph{Gaia} DR4 parallax. For J0337+1715, the combined parallax measurement includes only the \emph{Gaia} DR4 value, but the combined distance includes the photometric distance from \citet{Kaplan_0337}. The distance uncertainties reflect the $16$th and $84$th percentiles, and the reported value is the median of the distribution. References list all previous parallax and/or distance measurements used to generate the combined \emph{Gaia} DR4 distances. 
 }
\label{Tab:res}
\end{table*}
\begin{figure}
\centering
\includegraphics[width=0.95\linewidth]{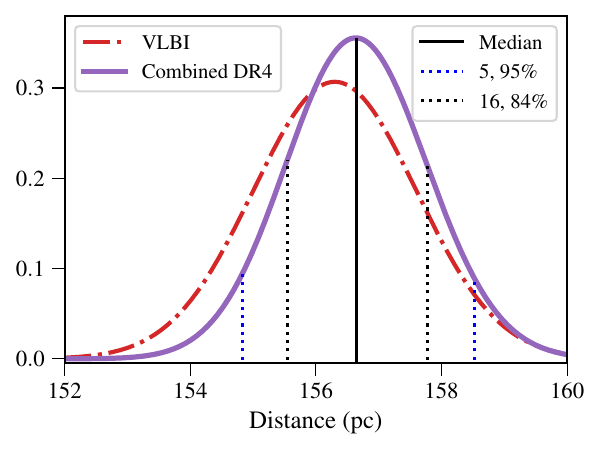}
\caption{Distances to J0437$-$4715. The previous VLBI distance is shown in red, and the result of combining this with the \emph{Gaia} DR4 parallax in purple. The 50th, 16th, and 84th percentiles, and 5th and 95th percentiles of the combined distance are marked.}
\label{fig:J0437}
\end{figure}

PSR J0437$-$4715 (J0437$-$4715 hereafter) is a nearby millisecond pulsar in a 5.7-day binary with a white dwarf companion \citep{Johnston, Verbiest}. We identify a counterpart in \emph{Gaia} with source ID 4789864076732331648, which has been associated with the pulsar in DR2, DR3, and now DR4 \citepalias{Moran2023}. The position of the companion in the color-magnitude diagram is consistent with a white dwarf. Furthermore, based on the FAP, this has a detection significance of $7.76\sigma$, making it a very confident association.

Several previous measurements of the parallax of J0437$-$4715 are available. VLBI observations by \citet{Dller08} give $\pi = 6.396 \pm 0.054$ mas, while pulsar timing measurements by \citet{Rear16} give $\pi = 6.37 \pm 0.09$ mas. An earlier timing measurement by \citet{NG15} reported a larger value of $\pi = 9.70 \pm 1.11$ mas. The \emph{Gaia} DR4 measurement is $6.06 \pm 0.39$ mas, a $\sim 25\%$ improvement on the DR3 parallax measurement $7.10 \pm 0.52$ mas reported in \citet{Moran2023}. This \emph{Gaia} DR4 parallax value and all that follow are corrected according to the biases discussed in \autoref{subsec:distance}. 

We combine the \emph{Gaia} DR4 parallax with the VLBI  and timing parallax measurements to obtain a distance of $156.7_{-1.1}^{+1.1}$ pc. \autoref{fig:J0437} shows the VLBI distance measurement (the most precise previous measurement) alongside the combined distance posterior.

\begin{figure}
\includegraphics[width=0.95\linewidth]{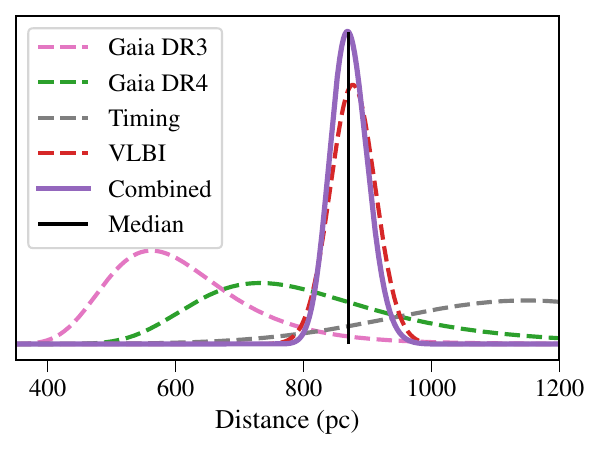}
\caption{Distances to the J1012$+$5307 system. We show the distances derived from each \emph{Gaia} parallax value, as well as the VLBI and timing parallax measurements \citep{Desvignes, Ding23}. The combined distance using \emph{Gaia} DR4 is shown in purple, with the median value marked in black. }
\label{fig:J1012}
\end{figure}

\subsection{J1012$+$5307: Confident Association} \label{subsec:J1012}

PSR J1012$+$5307 (J1012$+$5307 hereafter) is a binary MSP with a low-mass white dwarf companion \citep{Nicastro}. We identify a counterpart in \emph{Gaia} with source ID 851610861391010944, which has been associated with the pulsar in DR2, DR3, and now DR4. The positional agreement in DR4 gives a detection significance of $7.07\sigma$. Based on its position in the color-magnitude diagram, the companion is most likely a white dwarf.

Previous parallax measurements of J1012$+$5307 include a timing measurement of $\pi = 0.71 \pm 0.17$ mas by \citet{Desvignes}, and a VLBI measurement of $\pi = 1.17 \pm 0.04$ mas in \citet{Ding23}. The \emph{Gaia} DR3 parallax was $\pi = 1.74 \pm 0.29$ mas \citep{Moran2023}, whereas our DR4 measurement gives $\pi = 1.33 \pm 0.26$ mas. The DR4 value is therefore in much closer agreement with the VLBI measurement.

Combining the \emph{Gaia} DR4 parallax with the VLBI and timing measurements, we obtain a distance of $871_{-28}^{+30}$ pc. \autoref{fig:J1012} compares the distance posteriors obtained from the individual parallax measurements with the combined distance posterior.

\subsection{J1024$-$0719: Confident Association} \label{subsec: J1024}

J1024$-$0719 is an unusual MSP, with an ultra-wide orbit ($P_b > 200$ years) with a low-mass main-sequence companion \citep{Bassa, Kaplan}. The large orbital separation corresponds to an angular separation of up to $\sim150$ mas, so we do not expect the companion to be coincident with the pulsar on the sky.

We identify the same \emph{Gaia} source (ID 3775277872387310208) in DR2, DR3, and DR4, which was also reported by \citet{Ant}. Its mean angular separation from the pulsar is $72$ mas, corresponding to offsets of $80\sigma$ in right ascension and $213\sigma$ in declination. We therefore account for the expected orbital separation in our cross-match, adopting a positional criterion of $150$ mas. We also calculate the additional proper motion expected from the companion's orbital motion and find that the \emph{Gaia} source's proper motion is consistent with this prediction to within $3\sigma$.

Incorporating both the positional offset and the additional orbital motion of the companion into our false alarm probability calculation, we find an association significance of $6.07\sigma$. Furthermore, the companion's position in the color-magnitude diagram is consistent with a cool main-sequence star, as previously inferred by \citet{Kaplan, Bassa}.

The \emph{Gaia} DR4 parallax, $\pi = 0.97 \pm 0.21$ mas, is slightly more precise than the DR3 value of $\pi=0.86 \pm 0.28$ mas.
The distance to J1024$-$0719 however is primarily constrained by the VLBI parallax measurement, $\pi = 0.93 \pm 0.05$ mas \citep{Ding23}.
Including the timing parallax measurement, $\pi = 0.855 \pm 0.146$ mas, the combined \emph{Gaia} DR4 distance shifts modestly compared to the \emph{Gaia} DR3 estimate, from  $1155^{+67}_{-49}$ pc \citepalias{Moran2023} to $1084^{+56}_{-51}$ pc.

\begin{figure}
    \centering
    \includegraphics[width=0.95\linewidth]{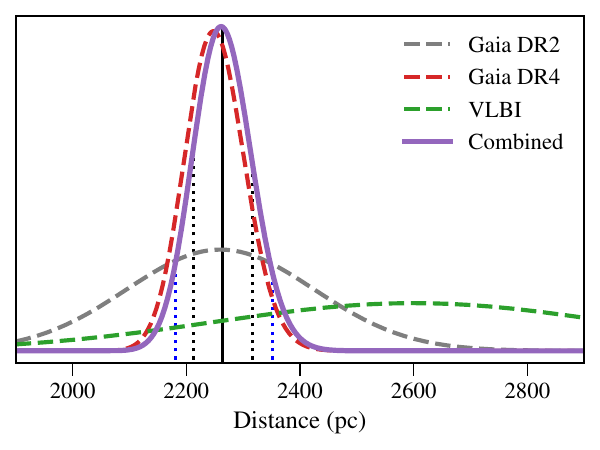}
    \caption{Distances to the B1259$-$63 system. The \emph{Gaia} DR2 distance is shown in gray \citep{Jennings}, the DR4 distance in red, and the VLBI distance in green \citep{B1259_dist}. The median of the combined distance is marked in solid black, the 16th/84th percentile bounds with black dotted lines, and the 5th/95th percentile bounds with blue dotted lines.}
    \label{fig:B1259}
\end{figure}

\subsection{B1259$-$63: Confident Association}\label{subsec: B1259}

B1259$-$63 is an unusual binary system, with a highly eccentric, long-period orbit ($P_b \sim 1237$ days) and a high-mass main-sequence companion \citep{B1259_discovery, B1259_timing}. It was not included in our previous DR2 and DR3 searches, but a counterpart was identified in \citet{Jennings} in \emph{Gaia} DR2. We identify the same counterpart in \emph{Gaia} DR4 with source ID 5862299960127967488, which was also reported by \citet{B1259_association, B1269_id2}. 
The FAP corresponds with a detection significance of $5.72\sigma$.

A VLBI parallax measurement by \citet{B1259_dist} gives $\pi = 0.38 \pm 0.05$ mas, corresponding to a distance of $2600 \pm 350$ pc. In \emph{Gaia} DR2, the parallax measurement is $\pi = 0.418 \pm 0.030$ mas, corresponding to a distance of $2260^{+200}_{-130}$ pc \citep{Jennings}.
Our \emph{Gaia} DR4 measurement of $\pi = 0.445 \pm 0.010$ mas is in excellent agreement with both values. Combining this with the VLBI measurement yields a distance estimate of $2264_{-50}^{+52}$ pc, which is three times more precise than the previous best measurement, and in agreement with the distance in \citet{B1269_id2}. We show the individual and combined distance posteriors in \autoref{fig:B1259}.

\subsection{J1036$-$8317: Confident Association}\label{J1036}

PSR J1036$-$8317 (hereafter J1036$-$8317) is in a binary system with a Helium white dwarf, which was identified previously in the \emph{Gaia} catalogue \citep{J1036}.
We identify this companion as Gaia source ID 5192229742737133696 in DR4 with a significance of $6.56\sigma$. The candidate's position on the color-magnitude diagram is consistent with that of a helium-rich white dwarf, firmly between the white-dwarf and main-sequence populations.

The \emph{Gaia} DR4 parallax, $\pi = 0.426 \pm 0.096$ mas, corresponds to a distance of $2441_{-454}^{+704}$ pc. This is more than twice the DM-derived distance under both electron density models, with discrepancies of $3.1\sigma$ and $3.6\sigma$ for \citetalias{NE2001} and \citetalias{YMW16}, respectively.

\subsection{J0337$+$1715: Confident Association}\label{J0337}

The companion of PSR J0337$+$1715 (J0337$+$1715 hereafter) was previously identified in \emph{Gaia} DR2 (source ID 44308738051547264; \citealt{Jennings}), classified as a hot white dwarf. We again identify this source as the companion using \emph{Gaia} DR4, and find that its position in \autoref{fig:hrd} is consistent with a hot white dwarf classification. We calculate the FAP of the system using the alternative method which does not apply proper-motion cuts, and find a false-alarm significance of $5.22\sigma$.

The \emph{Gaia} DR4 parallax measurement of $0.91 \pm 0.12$ mas is twice as precise as the DR2 measurement of $0.73 \pm 0.24$ mas. When combined with a photometric distance estimate based on the companion's light curve from \citet{Kaplan_0337} ($d=1300 \pm 80$ pc), we find a distance of $1264_{-75}^{+76}$ pc. This is nearly an order of magnitude more precise than the DR2-only based estimate of $1110^{+820}_{-120}$ pc \citep{Jennings}.

\subsection{J1417$-$4402: Tentative Identification of a Known Companion}\label{J1417}

The companion to PSR J1417$-$4402 (J1417$-$4402 hereafter) was also previously identified in Gaia DR2 \citep{Jennings}, which has been classified as a giant star \citep{J1417}. We tentatively identify this source in \emph{Gaia} DR4 (source ID 6096705840454620800), whose position in \autoref{fig:hrd} is consistent with a giant classification. However, the false alarm significance of the association, as calculated without proper-motion cuts, is below our threshold for confident associations at $1.52\sigma$. We discuss this candidate given its previous identification and calculate a new distance to the system, but emphasize that this is a \textit{candidate} identification of a known companion.

We report the DR4 parallax of $0.325 \pm 0.028$ mas, which improves upon the precision of the DR2 measurement, $\pi=0.221 \pm 0.071$, by a factor of $\sim 2.5$. Correspondingly, the distance estimate shifts from $4060^{+224}_{-520}$ pc using DR2 to $3105_{-246}^{+292}$ pc with DR4 \citep{Jennings}.

\subsection{J1723$-$2837: Tentative Identification of a Known Companion}\label{J1723}

PSR J1723$-$2837 (hereafter J1723$-$2837) is likely to be in a redback system with a main-sequence companion \citep{J1723}. The companion was previously identified in \emph{Gaia} DR2 by \citet{Jennings} (source ID 4059795674516044800), and its proper motion was used to measure the pulsar's proper motion. We tentatively identify the same source as the companion in \emph{Gaia} DR4, and find that its position in \autoref{fig:hrd} is consistent with a main-sequence classification. 
However, using the alternative FAP calculation without proper-motion cuts, the association has a significance of only $3.09\sigma$, below our threshold of $3.62\sigma$, so we do not classify it as a confident detection.

Because this source has already been established as the companion, we still compute an updated distance from the DR4 parallax of $1.15 \pm 0.03$ mas. This is a factor of $1.6$ more precise than the DR2 measurement of $1.08 \pm 0.05$ mas \citep{Jennings}. We find a distance of $873_{-23}^{+24}$ pc compared with the DR2 estimate of $910^{+50}_{-40}$ pc.

\section{Discussion} \label{sec:discussion}

\begin{table}
    \centering
    \renewcommand{\arraystretch}{1.2} 
    \begin{tabular}{|p{1.72cm}|p{2.65cm}|p{2.65cm}|}
    \hline
    \hline
    Pulsar  & DR3 Distance (pc) & DR4 Distance (pc)\\
        \hline
        \hline
        J0437$-$4715 & $156 _{-1.1}^{+1.1}$ & $156.7_{-1.1}^{+1.1}$ \\
        J1012$+$5307 & $864^{+23}_{-34}$  & $871_{-28}^{+30}$ \\
        J1024$-$0719 & $1155^{+67}_{-49}$  & $1084^{+56}_{-51}$ \\
       \hline  
        \hline
    \end{tabular}
    \caption{{Combined \emph{Gaia} distances for DR3 and DR4 for the three sources we find in both datasets. Errors indicate the $16$th and $84$th percentiles. The DR4 distances are the median of the distribution; the DR3 distances are the peak (most likely distance, from \citetalias{Moran2023}).}}
    \label{tab:Dist_comp}
\end{table}

In this work, we have presented the results of searching for optical counterparts to 1006 pulsars in \emph{Gaia} DR4 and identified 21 confident matches and two tentative ones. Ten more known companions are in DR4 but fail one of our tests. We have discussed eight of the matches in detail: six above our detection threshold and the two tentative re-identifications of known companions.

The improved astrometry in DR4 also allows us to reassess the tentative associations reported in DR3. None of the four tentative DR3 associations (J1732$-$5049, J1747$-$4036, which had two candidate counterparts, and J1843$-$1113) are recovered. Their DR3 significances were only $2.3$--$2.9\sigma$, and the corresponding candidates are now offset from the pulsar positions by $\gg 3\sigma$ and more than $100\sigma$ in some cases. These large positional discrepancies suggest that the DR3 candidates were chance alignments, consistent with the relatively low significance of the original associations. Their non-recovery illustrates the importance of improved astrometry for distinguishing true counterparts from chance alignments.

All three confident DR3 associations, J0437$-$4715, J1012$+$5307, and J1024$-$0719, are recovered, with detection significances of $6$--$8\sigma$. 
For these systems, the \emph{Gaia} parallax uncertainties decrease by $25\%$, $10\%$ and $25\%$ respectively, for an average improvement of $20\%$. This is smaller than the factor of two improvement in parallax precision anticipated from doubling the observing baseline \citep{GaiaDR4}. 

We show the impact this has on the combined distance estimates in \autoref{tab:Dist_comp}. For J0437$-$4715 and J1012$+$5307, the precision of the combined distances remain largely unchanged because the measurements are dominated by VLBI parallaxes. For J1024$-$0719 the updated \emph{Gaia} measurement leads to an approximately $8\%$ improvement in the combined distance constraint.

We also discuss five identifications in \emph{Gaia} DR4 of the associations previously reported in DR2: B1259$-$63, J1036$-$8317,  J0337$+$1715, J1417$-$4402 and  J1723$-$2837 \citep{Jennings, J1036}. Previous \emph{Gaia} parallax and distance measurements exist in the literature for all but J1036$-$8317. The DR4 parallax uncertainties are reduced by $67\%$, $50\%$, $61\%$, and $40\%$, respectively. These improvements translate into tighter distance constraints; the uncertainties improve by $69\%$, $5.6\%$, $28\%$, and $48\%$ from the previous most precise distance measurements. For J1036$-$8317, our measurement is the first parallax-based distance in the literature.

One avenue for improving these associations is through more precise pulsar astrometry from timing observations. In particular, independent proper-motion measurements for J1417$-$4402 and J1723$-$2837 would allow us to apply the proper-motion cuts in our FAP calculation, potentially increasing the significance of the association. Moreover, ongoing pulsar timing campaigns continue to improve timing solutions for many millisecond pulsars. For example, CHIME is monitoring NANOGrav pulsars at high cadence \citep{Agazie2026}, and the forthcoming IPTA DR3 will combine data from multiple regional timing arrays, with timing baselines of $\sim 30$ years \citep{IPTA_DR3}. These continued observations may improve pulsar astrometry, providing the positional and proper-motion constraints needed to identify additional optical counterparts in \emph{Gaia} DR4.

Further improvements are expected from \emph{Gaia} DR5, which will extend the astrometric observing baseline from 66 months to 10.5 years. This longer baseline is expected to improve the precision of basic astrometric parameters by approximately a factor of $\sqrt{2}$, with proper-motion uncertainties improving by a factor of $2\sqrt{2}$ \citep{GaiaDR4}. These improvements will provide greater sensitivity to faint and distant companions, potentially expanding the sample of MSPs with optical counterparts and independent distance measurements.

\appendix

\section{Search of the full sample}\label{app:known}

Our sample contains 1006 pulsars: all 868 pulsars with periods below 30 ms in version 2.9.0 of the ATNF catalogue \citep{ATNF}; 129 ATNF pulsars with periods of 30 to 100 ms that have a surface magnetic field below $10^{11}$ G or no measured period derivative; B1259$-$63 and J1141$-$6545, from our list of pulsars with measured orbital decay ($\dot{P}_b)$); and seven MeerKAT and FAST pulsars that are not in the catalogue. For 46 of the 58 MeerKAT or FAST pulsars, the published values for position and proper motion were more precise than ATNF, so we used those instead. 

We applied the tests of \autoref{subsec:cross_match} and the FAP of \autoref{subsec:FAP} to every pulsar, with the same threshold of $3 \times 10^{-4}$. As in \autoref{subsec:FAP}, we leave out the proper motion cut where the catalogue proper motion of the pulsar comes from \emph{Gaia}. For pulsars without a measured proper motion, the area $A$ uses the proper-motion errors of the \emph{Gaia} source. We take the source density from an annulus between 5 and 60 arcsec around each pulsar. Where no source in the annulus passes the proper-motion cut, we give the limit for three sources.

This gives confident detections for 15 pulsars besides those in \autoref{sec:results}, all with companions known before (upper part of \autoref{Tab:known}). For ten of them the catalogue position of the pulsar was taken from \emph{Gaia} (note $a$), and for nine of these ten, all but J1544$-$2555, the catalogue proper motion also comes from \emph{Gaia} or is not measured. These nine matches therefore rely on earlier identifications of the companions \citep[see][]{KoljonenLinares2023}.

We find 10 additional known companions in \emph{Gaia} DR4 which fail at least one test of \autoref{subsec:cross_match} (shown in the lower part of \autoref{Tab:known}). In each case the \emph{Gaia} source is within 0.3 arcsec of the radio position, and FAP is below $10^{-4}$.

The \emph{Gaia} sources of J1227$-$4853, J1622$-$0315, J2129$-$0429 and J2339$-$0533 are 37 to 262 mas from the radio positions. The proper motions of J0348$+$0432, J0435$+$3233 and J1816$+$4510 differ from the radio values by 4.8 to $13\sigma$, and the companions of J0435$+$3233 and J1816$+$4510 are also about 10 mas from the radio positions. J1023$+$0038, J1048$+$2339 and J1803$-$6707 fail by 3.0 to $5.4\sigma$.

\begin{table*}
\centering
\renewcommand{\arraystretch}{1.2}
\setlength{\tabcolsep}{3pt}
\begin{tabular}{llcccccc}
\hline
\hline
Pulsar & Type & \emph{Gaia} DR4 source ID & $G$ & Parallax (mas) & Distance (pc) & Confidence ($\sigma$) & Earlier match \\
\hline
\multicolumn{8}{l}{\emph{Confident detections}} \\
J0212$+$5321$\,^{a}$ & RB & 455282205716288384 & 14.32 & $0.923 \pm 0.014$ & $1084_{-16}^{+17}$ & 6.3 & \citealt{KoljonenLinares2023} \\
J0838$-$2827$\,^{a}$ & RB & 5645504747023158400 & 20.01 & $0.83 \pm 0.30$ & -- & 5.4 & \citealt{KoljonenLinares2023} \\
J0955$-$3947$\,^{a}$ & RB & 5419965878188457984 & 18.54 & $0.319 \pm 0.099$ & $3223_{-724}^{+1164}$ & 5.9 & \citealt{KoljonenLinares2023} \\
J1036$-$4353$\,^{a}$ & RB & 5367876720979404288 & 19.73 & $0.36 \pm 0.23$ & -- & 5.6 & \citealt{KoljonenLinares2023} \\
J1311$-$3430$\,^{b}$ & BW & 6179115508262195200 & 20.41 & $1.43 \pm 0.83$ & -- & 5.0 & \citealt{Jennings} \\
J1431$-$4715 & RB & 6098156298150016768 & 17.75 & $0.325 \pm 0.084$ & $3374_{-729}^{+1201}$ & 4.7 & \citealt{Jennings} \\
J1544$-$2555$\,^{a,b}$ & BW & 6235002859670996352 & 20.67 & $-2.66 \pm 1.30$ & -- & 5.2 & \citealt{KoljonenLinares2025} \\
J1555$-$2908$\,^{a,b}$ & BW & 6041127310076589056 & 20.41 & $0.55 \pm 0.76$ & -- & 5.2 & \citealt{KoljonenLinares2023} \\
J1653$-$0158$\,^{a}$ & BW & 4379227476242700928 & 20.45 & $0.92 \pm 0.57$ & -- & 5.0 & \citealt{KoljonenLinares2023} \\
J1810$+$1744 & BW & 4526229058440076288 & 20.02 & $0.63 \pm 0.41$ & -- & $>5.4$ & \citealt{Jennings} \\
J1910$-$5320$\,^{a}$ & RB & 6644467032871428992 & 19.09 & $-0.18 \pm 0.17$ & -- & 5.7 & \citealt{KoljonenLinares2023} \\
J1957$+$2516 & RB & 1834595731470345472 & 20.32 & $0.25 \pm 0.51$ & -- & 4.4 & \citealt{Jennings} \\
J1959$+$2048 & BW & 1823773960079216896 & 20.26 & $0.34 \pm 0.74$ & -- & $>4.7$ & \citealt{Ant} \\
J2039$-$5617$\,^{a}$ & RB & 6469722508861870080 & 18.55 & $0.58 \pm 0.12$ & $1819_{-324}^{+499}$ & 5.7 & \citealt{KoljonenLinares2023} \\
J2333$-$5526$\,^{a}$ & RB & 6496325574947304448 & 20.33 & $-0.19 \pm 0.33$ & -- & 6.0 & \citealt{KoljonenLinares2023} \\
\hline
\multicolumn{8}{l}{\emph{Known companions that fail a test}} \\
J0348$+$0432 & WD & 3273288485744249344 & 20.61 & $-0.03 \pm 0.77$ & -- & PM & \citealt{Jennings} \\
J0435$+$3233 & MS & 171833395176138240 & 16.68 & $0.531 \pm 0.068$ & $1926_{-222}^{+286}$ & pos., PM & \citealt{Yang2026} \\
J1023$+$0038 & RB & 3831382647922429952 & 16.31 & $0.770 \pm 0.042$ & $1353_{-35}^{+37}\,^{c}$ & pos., PM & \citealt{Jennings} \\
J1048$+$2339 & RB & 3990037124929068032 & 19.58 & $0.44 \pm 0.25$ & -- & pos., PM & \citealt{Jennings} \\
J1227$-$4853 & RB & 6128369984328414336 & 18.12 & $0.482 \pm 0.086$ & $2183_{-343}^{+495}$ & pos. & \citealt{Jennings} \\
J1622$-$0315 & RB & 4358428942492430336 & 19.24 & $0.66 \pm 0.24$ & -- & pos. & \citealt{KoljonenLinares2023} \\
J1803$-$6707$\,^{a}$ & RB & 6436867623955512064 & 19.40 & $0.05 \pm 0.20$ & -- & PM & \citealt{KoljonenLinares2023} \\
J1816$+$4510 & RB & 2115337192179377792 & 18.22 & $0.276 \pm 0.071$ & $3587_{-696}^{+1091}$ & pos., PM & \citealt{Jennings} \\
J2129$-$0429 & RB & 2672030065446134656 & 16.86 & $0.550 \pm 0.049$ & $1831_{-150}^{+180}$ & pos. & \citealt{Jennings} \\
J2339$-$0533 & RB & 2440660623886405504 & 18.98 & $0.37 \pm 0.16$ & -- & pos. & \citealt{Jennings} \\
\hline
\hline
\end{tabular}
\caption{The other 25 of the 1006 pulsars whose optical companions we find in \emph{Gaia} DR4. The upper part lists the 15 confident detections, with the significance of each match from its false-alarm probability (\autoref{subsec:FAP}), as in \autoref{Tab:res}; for J1810$+$1744 and J1959$+$2048 these are lower limits. The lower part lists ten known companions that fail the position test (pos.) or the proper-motion test (PM) of \autoref{subsec:cross_match}. Companion types are redback (RB), black widow (BW), white dwarf (WD) and main sequence (MS), from \citet{KoljonenLinares2025} except for J0348$+$0432 \citep{Antoniadis2013} and J0435$+$3233 \citep{Yang2026}. Parallaxes are from DR4, corrected with the bias given for each star. Distances are given only where the parallax is at least three times its error, and are defined as in \autoref{Tab:res}. The machine-readable version of this table also gives the \emph{Gaia} DR4 positions, proper motions and colors, and the offsets from the pulsars. The last column cites an earlier identification of the \emph{Gaia} source.
$^{a}$ The catalogue position of the pulsar was taken from \emph{Gaia}, so the match is not an independent test.
$^{b}$ DR4 flags the astrometry as unreliable.
$^{c}$ Combined with the VLBI parallax of $0.731 \pm 0.022$ mas \citep{Deller2012}.}
\label{Tab:known}
\end{table*}

\section{Parallax bias and pulsar masses}\label{app:masses}

The parallaxes in \emph{Gaia} DR4 have a tentative correction $Z < 0$ for each star \citep{Lindegren2026}, so the corrected parallax should be $\pi = \pi_{\rm DR4} - Z$. We apply it to all our \emph{Gaia} distances (\autoref{subsec:distance}). The correction is also important for pulsar masses measured from the orbit of the companion on the sky, since \emph{Gaia} measures the semi-major axis of this orbit as an angle, $\theta_{\rm c} = a_{\rm c}\,\pi$.

For B1259$-$63, VLBI gives the orbit of the pulsar as an angle too, $\theta_{\rm p} = a_{\rm p}\,\pi$. From Kepler's law in units of $M_\odot$, AU and years, we can write
\begin{equation}
M_{\rm p} = \frac{\theta_{\rm c}\,(\theta_{\rm p}+\theta_{\rm c})^2}{\pi^3 P_b^2}, \qquad
M_{\rm c} = \frac{\theta_{\rm p}\,(\theta_{\rm p}+\theta_{\rm c})^2}{\pi^3 P_b^2} .
\end{equation}
However, \citet{B1259_association} use $Z = 0$ and find $\pi = 0.40$ mas and $M_{\rm p} = 2.01_{-0.36}^{+0.42}\,M_\odot$. Correctly using $Z = -0.059$ mas,
\begin{equation}
M_{\rm p} \approx 2.01\,M_\odot \left(\frac{0.40}{0.40+0.059}\right)^{3} = 1.33\,M_\odot .
\end{equation}
\citet{B1269_id2} fit the same data with this $Z$ and find the similar value of $1.37_{-0.14}^{+0.15}\,M_\odot$.

For J2032$+$4127 and J2108$+$4516, two young pulsars outside our sample, timing gives the orbit of the pulsar as a length, $x = a_{\rm p}\sin i$. Then
\begin{equation}\label{eq:massratio}
q = \frac{M_{\rm c}}{M_{\rm p}} = \frac{x\,\pi}{\theta_{\rm c}\sin i}, \qquad
M_{\rm p} = \frac{x^3}{P_b^2\,\sin^3 i}\,\frac{(1+q)^2}{q^3}, \qquad
\frac{d\ln M_{\rm p}}{d\ln\pi} = -\frac{q+3}{q+1} ,
\end{equation}
or $M_{\rm p} \propto \pi^{-1.2}$ for $q \approx 8$. \citet{Shen2026} do not mention $Z$, and their parallaxes match $\pi_{\rm DR4}$. We repeated their fits to the DR4 epoch astrometry with \texttt{emcee} \citep{ForemanMackey2013}. The position, proper motion, parallax, a color term, $\theta_{\rm c}$, $i$ (flat in $\cos i$) and the node are free, and the other orbital elements are fixed to timing \citep{Luo2026, Andersen2023}. With $Z = 0$ we recover their $M_{\rm p}$. With $Z$ from DR4, $M_{\rm p}$ falls by 10\% for J2032$+$4127 and 20\% for J2108$+$4516 (\autoref{Tab:masses}), as expected by \autoref{eq:massratio}. \citet{Shen2026} note that J2108$+$4516 may be as heavy as the heaviest neutron stars known. We show that the corrected mass does not require this: its 95\% range is 1.3 to 2.6 $M_\odot$.

Assuming an error of $\pm 0.015$ mas in $Z$, as considered by \citet{B1269_id2}, changes $M_{\rm p}$ by $\pm 0.1\,M_\odot$ ($\pm 0.06\,M_\odot$ for J2032$+$4127). We note however that $Z$ is calibrated only for $11 < G < 21$, and the companions of B1259$-$63 ($G = 9.7$) and J2108$+$4516 ($G = 10.9$) are brighter than this. As such, the values of $Z$ are less certain. For J2032$+$4127, the orbital elements that we take from timing are based on only about a third of its 52-year orbit, and may change in the future.

For J1023$+$0038 (\autoref{Tab:known}), the parallax enters through the radius of the companion (not its orbit). If the companion fills its Roche lobe, its radius gives its mass, and with the measured mass ratio \citep{Deller2012}
\begin{equation}
M_{\rm p} = 7.1\,M_\odot \left(\frac{d}{2.20\,{\rm kpc}}\right)^{3} , \qquad d = \frac{1}{\pi} .
\end{equation}
The DR4 parallax gives $1.85_{-0.30}^{+0.38}\,M_\odot$ with $Z = 0$ and $1.46_{-0.22}^{+0.27}\,M_\odot$ with $Z = -0.058$ mas. With the VLBI parallax included, our distance of 1353 pc gives $1.65_{-0.13}^{+0.15}\,M_\odot$, close to the $1.71 \pm 0.16\,M_\odot$ that \citet{Deller2012} find from VLBI alone. If the companion does not fill its Roche lobe, these masses are lower limits.

\begin{table*}
\centering
\renewcommand{\arraystretch}{1.2}
\begin{tabular}{lcccccccl}
\hline
\hline
 & & Published & & \multicolumn{5}{c}{Refit} \\
\cline{3-3} \cline{5-9}
Pulsar & $Z$ & $M_{\rm p}$ ($Z = 0$) & & $\pi$ & $M_{\rm p}$ ($Z = 0$) & $M_{\rm p}$ & $M_{\rm c}$ & By \\
 & (mas) & ($M_\odot$) & & (mas) & ($M_\odot$) & ($M_\odot$) & ($M_\odot$) & \\
\hline
B1259$-$63 & $-0.059$ & $2.01_{-0.36}^{+0.42}\,^{a}$ & & $0.449 \pm 0.011$ & $1.91$ & $1.37_{-0.14}^{+0.15}$ & $13.8_{-1.1}^{+1.2}$ & \citet{B1269_id2} \\
J2032$+$4127 & $-0.052$ & $1.99_{-0.16}^{+0.21}\,^{b}$ & & $0.620 \pm 0.009$ & $2.02_{-0.16}^{+0.23}$ & $1.82_{-0.15}^{+0.21}$ & $14.8_{-1.9}^{+2.9}$ & This work \\
J2108$+$4516 & $-0.054$ & $2.53_{-0.37}^{+0.30}\,^{b}$ & & $0.332 \pm 0.010$ & $2.36_{-0.38}^{+0.42}$ & $1.89_{-0.30}^{+0.33}$ & $13.6_{-1.1}^{+2.8}$ & This work \\
\hline
\hline
\end{tabular}
\caption{Masses of the pulsars ($M_{\rm p}$) and their companions ($M_{\rm c}$) from the DR4 orbits of the companions. The columns marked $Z = 0$ leave out the parallax correction. Values are medians with 16th and 84th percentiles.
$^{a}$ \citet{B1259_association}.
$^{b}$ \citet{Shen2026}, with the timing orbits of \citet{Luo2026} and \citet{Andersen2023}.}
\label{Tab:masses}
\end{table*}

\begin{acknowledgments}
The authors are grateful to Shami Chatterjee for pointing us to \citet{B1259_association} and \citet{Shen2026}. A.M. is supported by NSF Grant No.~DGE-2437839. B.L. and C.M.F.M. are supported in part by NSF award PHY-2607948. C.M.F.M. thanks the Center for Computational Astrophysics at the Flatiron Institute for support. The Flatiron Institute is supported by the Simons Foundation.

This work has made use of data from the European Space Agency (ESA) mission \emph{Gaia} (\url{https://www.cosmos.esa.int/gaia}), processed by the \emph{Gaia} Data Processing and Analysis Consortium (DPAC, \url{https://www.cosmos.esa.int/web/gaia/dpac/consortium}). Funding for the DPAC has been provided by national institutions, in particular the institutions participating in the \emph{Gaia} Multilateral Agreement. 
\end{acknowledgments}

\facilities{Gaia}

\software{Astropy \citep{Astropy, Astropy2018, Astropy2022}, astroquery \citep{Astroquery2019}, Binary-Pulsar-Distances \citep{Deutsch2022}, dustmaps \citep{dustmaps_py}, emcee \citep{ForemanMackey2013}, Matplotlib \citep{matplotlib2007}, NumPy \citep{NumPy2020}, pandas \citep{Pandas2010}, psrqpy \citep{Psrqpy2018}, Pulsar Survey Scraper \citep{Kaplan2022}, PyGEDM \citep{Pygedm2021}, SciPy \citep{SciPy2020}. The authors also used Open AI's Claude Opus 5.5 for software development, FAP calculations and verifications, and manuscript proof reading.}

\label{sec:references}

\label{lastpage}
\end{document}